\documentclass[letterpaper]{llncs}
\usepackage[numbers]{natbib}

\renewcommand{\refname}{References}
\usepackage{url}
\usepackage{amsmath}
\usepackage{amssymb}
\usepackage{booktabs}
\usepackage{tikz}
\usetikzlibrary{positioning}
\definecolor{mmred}{RGB}{170,30,30}
\definecolor{okgreen}{RGB}{20,110,60}
\definecolor{lexgray}{RGB}{90,90,90}
\definecolor{hlblue}{RGB}{30,80,160}
\definecolor{hlorange}{RGB}{200,110,20}
\providecommand{\Description}[1]{}
\begin{document}

\title{Do Neural Retrievers Struggle with Morphological Mismatch in Indonesian?}
\titlerunning{Do Neural Retrievers Struggle with Morphological Mismatch in Indonesian?}
\author{Yohanes Andre Setiawan}
\authorrunning{Y. A. Setiawan}
\institute{Georgia Institute of Technology, Atlanta, GA, USA\\ \email{ysetiawan3@gatech.edu}}

\maketitle

\begin{abstract}
Dedicated retrieval models are often built for morphologically rich, lower-resource languages, on the assumption that off-the-shelf multilingual models serve them poorly. Indonesian is a good test of that assumption. It builds words with many prefixes and suffixes, but it is written in Latin script and is well represented in pretraining, so it is morphologically rich without being low-resource. We evaluate fourteen off-the-shelf retrieval setups, from BM25 to commercial embedding APIs, on the Wikipedia-based MIRACL-id and mr-TyDi-id collections. We compare queries with high and low morphological mismatch, meaning the query and its relevant passages use different forms of the same root. No neural setup scores significantly lower on high-mismatch queries than on low-mismatch ones. BM25 without its Indonesian stemmer, which we use as a positive control, does score lower on MIRACL-id, by about 10 nDCG@10 points, and on both benchmarks the stemmer helps much more on high-mismatch queries. The test can therefore detect a penalty of that size, and no neural setup shows one. Most mismatch in these benchmarks is mild, so our result does not cover strong mismatch.
\end{abstract}

\section{Introduction}
\label{sec:intro}

Retrieval models are increasingly multilingual, yet several recent works build language-specific retrieval models for morphologically rich, lower-resource languages, on the premise that off-the-shelf multilingual models serve them poorly \citep{mekonnen2025, kinyacolbert}. These works locate the problem in tokenization and limited pretraining coverage, and we do not dispute this premise where it holds. What is rarely tested is whether the need comes from morphological richness itself or from the low-resource status that usually comes with it. Indonesian lets us separate the two. It builds words with many prefixes and suffixes, but it is written in Latin script and is well represented in multilingual pretraining (148\,GiB in the CC-100 data used to train XLM-R \citep{xlmr}), unlike the lower-resource languages these works target. It is morphologically rich without being low-resource.

For example, the query \emph{Siapa pendiri Microsoft?} (`Who founded Microsoft?') has a relevant passage stating \emph{Microsoft didirikan oleh Bill Gates} (`Microsoft was founded by Bill Gates'). \emph{Pendiri} and \emph{didirikan} share the root \emph{diri} but carry different affixes, so a system that matches exact words misses the link. We call this \emph{morphological mismatch}.

Our research question is whether off-the-shelf neural retrievers score lower on Indonesian queries with high morphological mismatch than on queries with low mismatch. To answer it, we evaluate fourteen off-the-shelf retrieval setups on two Indonesian benchmarks (MIRACL-id and mr-TyDi-id), comparing the third of queries with the most mismatch against the third with the least (Section~\ref{sec:benchmark}). Mismatch is related to morphological complexity but is not the same thing.

None of the twelve neural setups is significantly worse on high-mismatch queries than on low-mismatch ones, on either benchmark. To check that the test can detect a penalty at all, we add a positive control, a system we expect to show one. BM25 without its Indonesian stemmer is that control, and on MIRACL-id it scores about 10 nDCG@10 points lower on high-mismatch queries. So the test can detect a penalty of that size, and no neural setup shows one. Smaller penalties are still possible, because the confidence intervals are wide and most mismatch in these benchmarks is mild. The open models also split Indonesian words into few pieces, about 1.6 subwords per word (the tokenizer fertility), and this number shows no significant difference between high- and low-mismatch queries. That agrees with the null result, but we cannot separate it from pretraining coverage, so we report it as an observation and not as a cause.

We contribute an evaluation of fourteen retrieval setups on Indonesian queries split by morphological mismatch, with unstemmed BM25 as a positive control, and we release the code that builds the query split and scores the runs.\footnote{\url{https://github.com/andre44s/indo-ir-bench-release}}

\section{Related Work}
\label{sec:related}

Recent work on retrieval for morphologically rich, lower-resource languages builds language-specific models for Amharic \citep{mekonnen2025} and Kinyarwanda \citep{kinyacolbert} and a dedicated retrieval benchmark for Turkish \citep{turkcolbert}. Where these works name a cause, it is tokenization and pretraining coverage, not morphology itself. Mekonnen et al.\ \citep{mekonnen2025} attribute the difficulty of multilingual retrieval on Amharic to data scarcity and suboptimal tokenization. KinyaColBERT \citep{kinyacolbert} names limited language coverage and poor subword tokenization in a low-resource setting. TurkColBERT \citep{turkcolbert} benchmarks dense and late-interaction models on morphologically rich, lower-resource Turkish and does not claim that a new architecture is needed. None of these works tests whether the need comes from morphological richness or from the low-resource status and limited coverage that usually come with it. Indonesian lets us test this, because it builds words with many affixes but is well represented in pretraining.

Tala \citep{tala2003} and Asian et al.\ \citep{asian2004testbed, asian2007} established that stemming does not greatly improve Indonesian retrieval effectiveness overall, much as in English, while its effect on individual queries varies widely. The affix-removal stemmer from this line of work \citep{adriani2007}, which the Sastrawi library implements, is still the standard one, and we use Sastrawi to build our query split. We repeat their comparison of BM25 with and without stemming, and we use the unstemmed version as the positive control for neural retrievers.

Indonesian NLP evaluation resources such as IndoLEM \citep{koto2020indolem}, IndoNLU \citep{wilie2020indonlu}, and IndoNLI \citep{mahendra2021indonli} target language understanding, not passage retrieval. The recent SEA-BED benchmark \citep{seabed} covers Southeast Asian languages broadly but focuses on single-vector embedding models. We instead focus on Indonesian retrieval, evaluate late-interaction models alongside single-vector ones, and split queries by morphology. Tokenizer fertility, the average number of subwords per word, is a standard measure of tokenizer quality \citep{rust2021}. Arnett and Bergen \citep{arnett2025} argue that gaps in model quality between languages do not come from morphological complexity itself but from other factors such as tokenization quality and training-data size. We measure fertility for our open models in Section~\ref{sec:analysis}.

\section{Experimental Setup}
\label{sec:benchmark}

\subsection{Datasets}
We evaluate on two large open Indonesian passage-retrieval collections, MIRACL-id \citep{zhang2023miracl} (1{,}446{,}315 passages, 960 dev queries) and mr-TyDi-id \citep{zhang2021mrtydi} (1{,}469{,}399 passages, 1{,}224 dev queries).
Both corpora come from Wikipedia. The two benchmarks are not independent, because all 960 MIRACL-id queries also appear in mr-TyDi-id. MIRACL-id differs in its judgments and its passages. It has about 3.2 relevant passages per query against 1.0 in mr-TyDi-id, and it cuts Wikipedia into passages differently. We therefore use mr-TyDi-id only to check that a finding does not depend on one set of judgments or one passage split.

\subsection{Retrieval setups}
We pick representative off-the-shelf systems from the main retrieval families rather than a complete list. (i)~Lexical. BM25 \citep{bm25} ($k_1=0.9$, $b=0.4$) with the Lucene Indonesian analyzer, which stems words and removes Indonesian stopwords, and the same BM25 with a standard English analyzer instead, which leaves Indonesian affixes in place (BM25 no-stem in the tables, unstemmed BM25 in the text). (ii)~Dense single-vector bi-encoders \citep{dpr}. mContriever \citep{contriever}, mE5-large \citep{me5}, BGE-M3 in dense mode \citep{bgem3}, and two Indonesian-adapted fine-tunes, Lazarus-e5-small \citep{lazare5small} (from multilingual E5) and Lazarus-NusaBERT-large \citep{wongso2025nusabert}. (iii)~Sparse neural \citep{splade}. BGE-M3 in sparse mode. (iv)~Late interaction \citep{colbert, santhanam2022colbertv2}. Jina-ColBERT-v2 \citep{jinacolbertv2} and ColBERT-XM \citep{colbertxm}. (v)~Commercial embedding APIs, queried in May 2026. OpenAI text-embedding-3-small (1{,}536d) and text-embedding-3-large (3{,}072d), Voyage voyage-3-large (1{,}024d), and Cohere embed-v4.0 (1{,}536d). Voyage and Cohere embed queries and passages with their query and document settings, OpenAI has no such setting, and all APIs use their default embedding size in full precision. OpenAI inputs are truncated at 8{,}000 tokens and the others at the provider default. The dense models and the commercial APIs rank passages by the similarity between query and passage embeddings (cosine, or dot product for mContriever). Every neural setup scores all passages for each query, with no approximate search. None is fine-tuned for this study.

\subsection{Splitting queries by morphological mismatch}

We split queries by the morphological mismatch between each query and its relevant passages (the official relevance judgments). We stem every alphabetic query and passage word of at least three letters with the Sastrawi stemmer \citep{sastrawi}. For each query root that also appears in a relevant passage, we check whether the passage uses the same word form as the query. The mismatch ratio is the share of these roots where it does not, counted over all relevant passages together rather than averaged per word. In the Section~\ref{sec:intro} example the ratio is 1/2, because \emph{diri} appears in a different form, \emph{Microsoft} appears unchanged, and \emph{siapa} is not in the passage and so is not counted. A query that shares no root with its relevant passages gets a ratio of 0, which happens for 2 MIRACL-id queries and 10 mr-TyDi-id queries. We then sort queries by this ratio and split them into thirds, with ties broken by dataset order. High is the third with the most mismatch and Low the third with the least, and H--L is the nDCG@10 of High minus that of Low. Most queries carry no mismatch at all (61\% on MIRACL-id, 79\% on mr-TyDi-id), so Low contains only zero-mismatch queries. On mr-TyDi-id the zero-mismatch queries also reach into High, where 152 of the 408 queries have no mismatch.

Because the split measures how often a shared root changes its word form, BM25 without stemming should suffer from it more than stemmed BM25 or neural retrievers. This makes unstemmed BM25 our positive control, which Section~\ref{sec:results} tests.

\subsection{Metrics and statistical protocol}
\label{sec:setup}
We report nDCG@10 (normalized discounted cumulative gain, computed with pytrec\_eval \citep{vangysel2018pytreceval}) as the primary metric and keep per-query scores for paired testing. Each run keeps the top 100 passages per query, but nDCG@10 uses only the first ten, so the depth does not change the reported scores. The confidence interval of H--L comes from a bootstrap over query ids (1{,}000 resamples, seed 42) that resamples the two thirds independently, while comparisons between setups use a per-query paired bootstrap \citep{sakai2006bootstrap} that pairs the same resample across setups. Because the split depends only on queries and judgments, every setup is scored on the same queries. We read each H--L interval in two ways, as a significance test and as a bound on how large a penalty it still allows (Section~\ref{sec:results}). All intervals are 95\% bootstrap confidence intervals and all tests are two-sided. Dataset versions, model versions, and seeds are fixed. The released scripts rebuild the split and rerun every setup, but the commercial APIs were queried in May 2026 and can change, so their numbers may not reproduce exactly. Language models assisted with code and prose drafting. All experimental design, data, and claims were verified by the author.

\section{Results}
\label{sec:results}

\begin{table}
  \caption{Results on MIRACL-id. High and Low are the high- and low-mismatch thirds of the queries. $\dagger$ marks a CI that does not include zero.}
  \label{tab:panel}
  \small
  \centering
  \setlength{\tabcolsep}{3pt}
  \begin{tabular}{ll r rr r@{\,}l}
    \toprule
    & & \multicolumn{3}{c}{nDCG@10} & & \\
    \cmidrule(lr){3-5}
    Setup & Family & All & High & Low & \multicolumn{2}{c}{High$-$Low (95\% CI)} \\
    \midrule
    BM25 & lexical & 44.86 & 42.78 & 42.69 & $+0.09$ & {\scriptsize$[\text{-}5.0,5.4]$} \\
    \textbf{BM25 no-stem} & \textbf{lexical} & \textbf{39.36} & \textbf{30.21} & \textbf{40.45} & $\mathbf{-10.23}^{\dagger}$ & {\scriptsize$[\text{-}15.1,\text{-}5.1]$} \\
    \cmidrule(lr){1-7}
    Laz-e5-sm & dense & 46.06 & 44.86 & 45.56 & $-0.70$ & {\scriptsize$[\text{-}5.8,4.4]$} \\
    mContriever & dense & 39.01 & 38.55 & 37.81 & $+0.74$ & {\scriptsize$[\text{-}4.5,6.0]$} \\
    Laz-NusaBERT & dense & 44.33 & 42.50 & 44.09 & $-1.59$ & {\scriptsize$[\text{-}6.9,3.9]$} \\
    mE5-lg & dense & 52.85 & 50.46 & 52.85 & $-2.39$ & {\scriptsize$[\text{-}7.6,3.1]$} \\
    BGE-M3 dense & dense & 56.00 & 54.13 & 55.92 & $-1.79$ & {\scriptsize$[\text{-}6.9,3.5]$} \\
    BGE-M3 sparse & sparse & 48.98 & 44.37 & 48.49 & $-4.12$ & {\scriptsize$[\text{-}9.0,1.5]$} \\
    Jina-ColBERT & late-int. & 55.73 & 52.75 & 55.51 & $-2.76$ & {\scriptsize$[\text{-}7.9,2.1]$} \\
    ColBERT-XM & late-int. & 52.15 & 48.63 & 51.88 & $-3.25$ & {\scriptsize$[\text{-}8.5,2.0]$} \\
    \cmidrule(lr){1-7}
    OpenAI te3-sm & commercial & 46.06 & 45.61 & 44.30 & $+1.31$ & {\scriptsize$[\text{-}3.8,6.0]$} \\
    OpenAI te3-lg & commercial & 49.83 & 48.02 & 49.94 & $-1.92$ & {\scriptsize$[\text{-}6.5,3.1]$} \\
    Voyage-3-lg & commercial & 47.27 & 46.32 & 46.67 & $-0.36$ & {\scriptsize$[\text{-}5.6,4.5]$} \\
    Cohere emb-v4 & commercial & 54.00 & 52.67 & 53.50 & $-0.83$ & {\scriptsize$[\text{-}5.8,4.3]$} \\
    \bottomrule
  \end{tabular}
\end{table}

\begin{table}
  \caption{Results on mr-TyDi-id, with the same columns as Table~\ref{tab:panel}.}
  \label{tab:panel-tydi}
  \small
  \centering
  \setlength{\tabcolsep}{3pt}
  \begin{tabular}{ll r rr r@{\,}l}
    \toprule
    & & \multicolumn{3}{c}{nDCG@10} & & \\
    \cmidrule(lr){3-5}
    Setup & Family & All & High & Low & \multicolumn{2}{c}{High$-$Low (95\% CI)} \\
    \midrule
    BM25 & lexical & 33.74 & 37.97 & 31.01 & $+6.95^{\dagger}$ & {\scriptsize$[1.9,12.1]$} \\
    \textbf{BM25 no-stem} & \textbf{lexical} & \textbf{29.55} & \textbf{26.00} & \textbf{29.76} & $\mathbf{-3.75}$ & {\scriptsize$[\text{-}8.5,1.0]$} \\
    \cmidrule(lr){1-7}
    Laz-e5-sm & dense & 61.33 & 59.05 & 61.14 & $-2.09$ & {\scriptsize$[\text{-}7.3,3.1]$} \\
    mContriever & dense & 44.57 & 43.76 & 44.98 & $-1.22$ & {\scriptsize$[\text{-}6.4,3.7]$} \\
    Laz-NusaBERT & dense & 61.75 & 60.43 & 61.73 & $-1.30$ & {\scriptsize$[\text{-}6.5,3.7]$} \\
    mE5-lg & dense & 73.73 & 74.10 & 72.67 & $+1.43$ & {\scriptsize$[\text{-}3.5,5.8]$} \\
    BGE-M3 dense & dense & 73.80 & 73.85 & 73.22 & $+0.63$ & {\scriptsize$[\text{-}4.2,5.2]$} \\
    BGE-M3 sparse & sparse & 53.79 & 53.08 & 56.45 & $-3.37$ & {\scriptsize$[\text{-}8.8,2.0]$} \\
    Jina-ColBERT & late-int. & 72.14 & 71.59 & 71.63 & $-0.04$ & {\scriptsize$[\text{-}4.8,4.6]$} \\
    ColBERT-XM & late-int. & 63.19 & 64.36 & 61.97 & $+2.39$ & {\scriptsize$[\text{-}2.9,7.5]$} \\
    \cmidrule(lr){1-7}
    OpenAI te3-sm & commercial & 58.04 & 58.10 & 57.15 & $+0.95$ & {\scriptsize$[\text{-}4.1,5.9]$} \\
    OpenAI te3-lg & commercial & 68.05 & 69.76 & 67.10 & $+2.67$ & {\scriptsize$[\text{-}2.2,7.4]$} \\
    Voyage-3-lg & commercial & 60.40 & 61.82 & 57.94 & $+3.87$ & {\scriptsize$[\text{-}1.2,9.0]$} \\
    Cohere emb-v4 & commercial & 71.33 & 71.72 & 71.25 & $+0.47$ & {\scriptsize$[\text{-}4.1,5.0]$} \\
    \bottomrule
  \end{tabular}
\end{table}

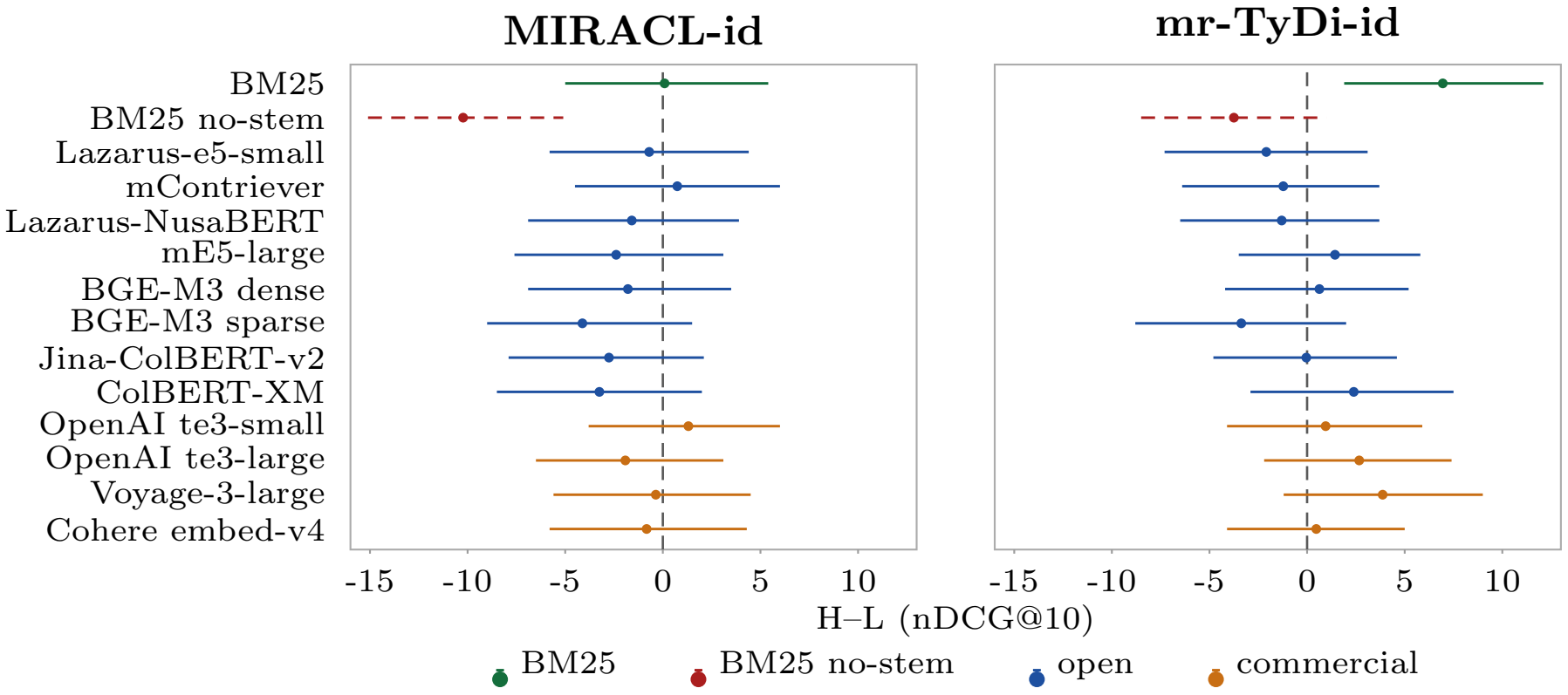
\begin{figure}[t]
\centering
\footnotesize
\begin{tikzpicture}[x=0.148cm, y=0.26cm]
  \tikzset{
    hlneural/.style={hlblue, line width=0.55pt},
    hlclosed/.style={hlorange, line width=0.55pt},
    hllex/.style={okgreen, line width=0.55pt},
    hlctrl/.style={mmred, densely dashed, line width=0.55pt},
  }
  \def\xmin{-16}
  \def\xmax{13}
  \def\panelw{29}
  \foreach \lab/\y in {
      BM25/14,
      BM25 no-stem/13,
      Lazarus-e5-small/12,
      mContriever/11,
      Lazarus-NusaBERT/10,
      mE5-large/9,
      BGE-M3 dense/8,
      BGE-M3 sparse/7,
      Jina-ColBERT-v2/6,
      ColBERT-XM/5,
      OpenAI te3-small/4,
      OpenAI te3-large/3,
      Voyage-3-large/2,
      Cohere embed-v4/1} {
    \node[anchor=east, font=\scriptsize, inner sep=1pt] at (0,\y) {\lab};
  }
  \def\hlci#1#2#3#4#5#6{%
    \draw[#5] (#2,#1) -- (#4,#1);
    \fill[#6] (#3,#1) circle (1.05pt);
  }
  \begin{scope}[shift={(17,0)}]
    \node[font=\footnotesize\bfseries, anchor=south] at (-1.5,14.7) {MIRACL-id};
    \draw[lexgray!50] (\xmin,0.4) rectangle (\xmax,14.55);
    \draw[lexgray, densely dashed, line width=0.5pt] (0,0.4) -- (0,14.55);
    \hlci{14}{-5.0}{0.09}{5.4}{hllex}{okgreen}
    \hlci{13}{-15.1}{-10.23}{-5.1}{hlctrl}{mmred}
    \hlci{12}{-5.8}{-0.70}{4.4}{hlneural}{hlblue}
    \hlci{11}{-4.5}{0.74}{6.0}{hlneural}{hlblue}
    \hlci{10}{-6.9}{-1.59}{3.9}{hlneural}{hlblue}
    \hlci{9}{-7.6}{-2.39}{3.1}{hlneural}{hlblue}
    \hlci{8}{-6.9}{-1.79}{3.5}{hlneural}{hlblue}
    \hlci{7}{-9.0}{-4.12}{1.5}{hlneural}{hlblue}
    \hlci{6}{-7.9}{-2.76}{2.1}{hlneural}{hlblue}
    \hlci{5}{-8.5}{-3.25}{2.0}{hlneural}{hlblue}
    \hlci{4}{-3.8}{1.31}{6.0}{hlclosed}{hlorange}
    \hlci{3}{-6.5}{-1.92}{3.1}{hlclosed}{hlorange}
    \hlci{2}{-5.6}{-0.36}{4.5}{hlclosed}{hlorange}
    \hlci{1}{-5.8}{-0.83}{4.3}{hlclosed}{hlorange}
    \foreach \x in {-15,-10,-5,0,5,10} {
      \draw[lexgray!60] (\x,0.4) -- ++(0,-0.12);
      \node[font=\scriptsize, anchor=north] at (\x,0.25) {\x};
    }
  \end{scope}
  \begin{scope}[shift={(50,0)}]
    \node[font=\footnotesize\bfseries, anchor=south] at (-1.5,14.7) {mr-TyDi-id};
    \draw[lexgray!50] (\xmin,0.4) rectangle (\xmax,14.55);
    \draw[lexgray, densely dashed, line width=0.5pt] (0,0.4) -- (0,14.55);
    \hlci{14}{1.9}{6.95}{12.1}{hllex}{okgreen}
    \hlci{13}{-8.5}{-3.75}{1.0}{hlctrl}{mmred}
    \hlci{12}{-7.3}{-2.09}{3.1}{hlneural}{hlblue}
    \hlci{11}{-6.4}{-1.22}{3.7}{hlneural}{hlblue}
    \hlci{10}{-6.5}{-1.30}{3.7}{hlneural}{hlblue}
    \hlci{9}{-3.5}{1.43}{5.8}{hlneural}{hlblue}
    \hlci{8}{-4.2}{0.63}{5.2}{hlneural}{hlblue}
    \hlci{7}{-8.8}{-3.37}{2.0}{hlneural}{hlblue}
    \hlci{6}{-4.8}{-0.04}{4.6}{hlneural}{hlblue}
    \hlci{5}{-2.9}{2.39}{7.5}{hlneural}{hlblue}
    \hlci{4}{-4.1}{0.95}{5.9}{hlclosed}{hlorange}
    \hlci{3}{-2.2}{2.67}{7.4}{hlclosed}{hlorange}
    \hlci{2}{-1.2}{3.87}{9.0}{hlclosed}{hlorange}
    \hlci{1}{-4.1}{0.47}{5.0}{hlclosed}{hlorange}
    \foreach \x in {-15,-10,-5,0,5,10} {
      \draw[lexgray!60] (\x,0.4) -- ++(0,-0.12);
      \node[font=\scriptsize, anchor=north] at (\x,0.25) {\x};
    }
  \end{scope}
  \node[font=\scriptsize, anchor=north] at (32,-0.75) {H--L (nDCG@10)};
  \node[font=\scriptsize, anchor=north] at (32,-2.1) {%
    \tikz[baseline=-0.6pt]\draw[hllex] (0,0) -- (0.4,0) node[midway, circle, fill=okgreen, inner sep=1.2pt] {};~BM25\qquad
    \tikz[baseline=-0.6pt]\draw[hlctrl] (0,0) -- (0.4,0) node[midway, circle, fill=mmred, inner sep=1.2pt] {};~BM25 no-stem\qquad
    \tikz[baseline=-0.6pt]\draw[hlneural] (0,0) -- (0.4,0) node[midway, circle, fill=hlblue, inner sep=1.2pt] {};~open\qquad
    \tikz[baseline=-0.6pt]\draw[hlclosed] (0,0) -- (0.4,0) node[midway, circle, fill=hlorange, inner sep=1.2pt] {};~commercial};
\end{tikzpicture}
\caption{\textbf{H--L morphology-mismatch gaps.} Point estimate and 95\% bootstrap CI per setup (Tables~\ref{tab:panel}--\ref{tab:panel-tydi}). Neural intervals include zero on both benchmarks. BM25 no-stem shows a significant penalty on MIRACL-id.}
\Description{Forest plot of H-L morphology-mismatch gaps with 95 percent confidence intervals for fourteen retrieval setups on MIRACL-id and mr-TyDi-id. Neural intervals cross zero on both panels. BM25 no-stem lies left of zero on MIRACL-id.}
\label{fig:forest}
\end{figure}

Across all twelve neural setups on both benchmarks, H--L is small and never statistically significant (Tables~\ref{tab:panel}--\ref{tab:panel-tydi}, Figure~\ref{fig:forest}). The only significant gaps are in the two BM25 setups. Unstemmed BM25, our deliberately weakened positive control, has a $-10.23$ gap on MIRACL-id, while stemmed BM25 shows a positive $+6.95$ gap on mr-TyDi-id (its high-mismatch queries score higher).

A single null result is weak evidence, since a gap near zero could also mean the test was too weak to detect a penalty. The unstemmed control shows that the test can detect a large one on MIRACL-id. Without the Indonesian analyzer, BM25 no longer strips affixes to a common root, so it only matches words written in the same form. On MIRACL-id it therefore scores much lower on the high-mismatch queries than on the low-mismatch ones (H--L $=-10.23$, 95\% CI $[-15.1,-5.1]$). Compared with this control, every one of the twelve neural setups has a significantly smaller penalty on MIRACL-id (each neural H--L minus the control's H--L, from $+6.1$ to $+11.5$ in a paired bootstrap, with every 95\% CI above zero). The lowest neural CI bound is $-8.99$ on MIRACL-id and $-8.81$ on mr-TyDi-id (both BGE-M3 sparse). These bounds exclude a gap as large as the MIRACL-id control ($-10.23$), but not moderate ones.

On mr-TyDi-id the control's own gap is $-3.75$ and not significant. The stemmer still helps much more on high-mismatch queries on both benchmarks. Over all queries, the Indonesian analyzer raises BM25 by $+5.50$ nDCG@10 on MIRACL-id and $+4.19$ on mr-TyDi-id (paired bootstrap). On the High third the gain is $+12.6$ on MIRACL-id and $+12.0$ on mr-TyDi-id, against $+2.2$ and $+1.3$ on the Low third. A paired bootstrap with 2{,}000 resamples puts the difference between the High and Low gains at $+10.33$ (95\% CI $[7.31,13.50]$) on MIRACL-id and $+10.71$ ($[7.85,13.68]$) on mr-TyDi-id.

\section{Analysis}
\label{sec:analysis}

The eight open neural setups use only three tokenizers. Six of them (mE5-large, BGE-M3 dense and sparse, Lazarus-e5-small, Jina-ColBERT-v2, and ColBERT-XM) use the XLM-R tokenizer \citep{xlmr}, Lazarus-NusaBERT-large uses the NusaBERT tokenizer, and mContriever uses the multilingual BERT one. Fertility is low. On a sample of 10{,}000 MIRACL-id passages it is between 1.60 and 1.70 subwords per word for all three tokenizers, so words are not broken into many pieces. Fertility also shows no significant difference between high- and low-mismatch queries. On the MIRACL-id dev queries, the High-minus-Low difference is $+0.032$ subwords per word for XLM-R, $+0.017$ for NusaBERT, and $+0.015$ for multilingual BERT, and a bootstrap over queries gives a 95\% CI that includes zero for all three. Fertility is tied to pretraining coverage, so we treat these numbers as an observation and not as a cause. Commercial APIs do not expose their tokenizers, so we cannot check this for them.

\section{Limitations and Future Work}
\label{sec:discussion}

This null result does not say how much fine-tuning the same base model on Indonesian could still add, and high absolute nDCG does not show that little room remains. A controlled experiment that fine-tunes one base model on Indonesian would answer that directly, and we leave it open. Both benchmarks are formal Wikipedia text, so code-mixing, reduplication, and the colloquial word forms collected in IndoCollex \citep{wibowo2021indocollex} are barely represented. The split into thirds comes from an automatic stemmer and was not checked by hand. The benchmarks also hold few strongly mismatched queries. Only 52 of 960 MIRACL-id queries and 161 of 1{,}224 mr-TyDi-id queries have a mismatch ratio above 0.33, and the High third averages about 0.2 on both. Our test therefore covers mild mismatch well and strong mismatch only thinly. Our claim covers one language, these fourteen setups, and these two collections under this split.

\section{Conclusion}
\label{sec:conclusion}

Across fourteen off-the-shelf setups on MIRACL-id and mr-TyDi-id, neural retrievers do not score significantly lower on high-mismatch queries than on low-mismatch ones, whereas unstemmed BM25 does on MIRACL-id. The open models' tokenizer fertility is low and shows no significant difference between high- and low-mismatch queries, which agrees with that result but does not show a cause. The answer to our research question is that we find no significant penalty, at least for the mild mismatch these benchmarks contain. In practice, for formal Indonesian text, morphology alone is not a reason to build an Indonesian-specific retriever, but a team that uses BM25 should keep the Indonesian stemmer. Testing strong mismatch needs a benchmark with many more such queries.

\bibliographystyle{splncs04}
\bibliography{refs}

\begin{thebibliography}{10}
\providecommand{\url}[1]{\texttt{#1}}
\providecommand{\urlprefix}{URL }
\providecommand{\doi}[1]{https://doi.org/#1}

\bibitem{adriani2007}
Adriani, M., Asian, J., Nazief, B., Tahaghoghi, S.M.M., Williams, H.E.:
  Stemming {I}ndonesian: A confix-stripping approach. ACM Transactions on Asian
  Language Information Processing  \textbf{6}(4) (2007).
  \doi{10.1145/1316457.1316459}

\bibitem{arnett2025}
Arnett, C., Bergen, B.K.: Why do language models perform worse for
  morphologically complex languages? In: Proceedings of the 31st International
  Conference on Computational Linguistics (COLING). pp. 6607--6623 (2025),
  \url{https://aclanthology.org/2025.coling-main.441/}

\bibitem{asian2007}
Asian, J.: Effective Techniques for Indonesian Text Retrieval. Ph.D. thesis,
  RMIT University, Melbourne, Australia (2007)

\bibitem{asian2004testbed}
Asian, J., Williams, H.E., Tahaghoghi, S.M.M.: A testbed for {I}ndonesian text
  retrieval. In: Proceedings of the 9th Australasian Document Computing
  Symposium (ADCS) (2004)

\bibitem{bgem3}
Chen, J., Xiao, S., Zhang, P., Luo, K., Lian, D., Liu, Z.: {M3-Embedding}:
  Multi-linguality, multi-functionality, multi-granularity text embeddings
  through self-knowledge distillation. In: Findings of the Association for
  Computational Linguistics: ACL 2024. pp. 2318--2335 (2024)

\bibitem{xlmr}
Conneau, A., Khandelwal, K., Goyal, N., Chaudhary, V., Wenzek, G., Guzm{\'a}n,
  F., Grave, E., Ott, M., Zettlemoyer, L., Stoyanov, V.: Unsupervised
  cross-lingual representation learning at scale. In: Proceedings of the 58th
  Annual Meeting of the Association for Computational Linguistics (ACL) (2020)

\bibitem{turkcolbert}
Ezerceli, {\"O}., El~Hussieni, M., Ta{\c{s}}, S., Bayraktar, R.,
  Terzio{\u{g}}lu, F.B., {\c{C}}elebi, Y., Asker, Y.: {TurkColBERT}: A
  benchmark of dense and late-interaction models for {T}urkish information
  retrieval (2025), arXiv:2511.16528

\bibitem{splade}
Formal, T., Piwowarski, B., Clinchant, S.: {SPLADE}: Sparse lexical and
  expansion model for first stage ranking. In: Proceedings of the 44th
  International ACM SIGIR Conference on Research and Development in Information
  Retrieval (2021)

\bibitem{contriever}
Izacard, G., Caron, M., Hosseini, L., Riedel, S., Bojanowski, P., Joulin, A.,
  Grave, E.: Unsupervised dense information retrieval with contrastive
  learning. Transactions on Machine Learning Research (TMLR)  (2022)

\bibitem{jinacolbertv2}
Jha, R., Wang, B., G{\"u}nther, M., Mastrapas, G., Sturua, S., Mohr, I.,
  Koukounas, A., Akram, M.K., Wang, N., Xiao, H.: {Jina-ColBERT-v2}: A
  general-purpose multilingual late interaction retriever (2024),
  arXiv:2408.16672

\bibitem{dpr}
Karpukhin, V., O{\u{g}}uz, B., Min, S., Lewis, P., Wu, L., Edunov, S., Chen,
  D., Yih, W.t.: Dense passage retrieval for open-domain question answering.
  In: Proceedings of the 2020 Conference on Empirical Methods in Natural
  Language Processing (EMNLP) (2020)

\bibitem{colbert}
Khattab, O., Zaharia, M.: {ColBERT}: Efficient and effective passage search via
  contextualized late interaction over {BERT}. In: Proceedings of the 43rd
  International ACM SIGIR Conference on Research and Development in Information
  Retrieval. pp. 39--48 (2020). \doi{10.1145/3397271.3401075}

\bibitem{koto2020indolem}
Koto, F., Rahimi, A., Lau, J.H., Baldwin, T.: {IndoLEM} and {IndoBERT}: A
  benchmark dataset and pre-trained language model for {Indonesian} {NLP}. In:
  Proceedings of the 28th International Conference on Computational Linguistics
  (COLING). pp. 757--770 (2020)

\bibitem{lazare5small}
{LazarusNLP}: {all-indo-e5-small-v4}: Indonesian sentence embeddings.
  \url{https://huggingface.co/LazarusNLP/all-indo-e5-small-v4} (2024), model
  card

\bibitem{colbertxm}
Louis, A., Saxena, V., van Dijck, G., Spanakis, G.: {ColBERT-XM}: A modular
  multi-vector representation model for zero-shot multilingual information
  retrieval. In: Proceedings of the 31st International Conference on
  Computational Linguistics (COLING). pp. 4370--4383 (2025)

\bibitem{mahendra2021indonli}
Mahendra, R., Aji, A.F., Louvan, S., Rahman, F., Vania, C.: {IndoNLI}: A
  natural language inference dataset for {Indonesian}. In: Proceedings of the
  2021 Conference on Empirical Methods in Natural Language Processing (EMNLP)
  (2021)

\bibitem{mekonnen2025}
Mekonnen, K.A., Alemneh, Y.W., de~Rijke, M.: Optimized text embedding models
  and benchmarks for {A}mharic passage retrieval. In: Findings of the
  Association for Computational Linguistics: ACL 2025. pp. 10428--10445.
  Association for Computational Linguistics, Vienna, Austria (2025).
  \doi{10.18653/v1/2025.findings-acl.543}

\bibitem{kinyacolbert}
Nzeyimana, A., Niyongabo~Rubungo, A.: {KinyaColBERT}: A lexically grounded
  retrieval model for low-resource retrieval-augmented generation (2025),
  arXiv:2507.03241

\bibitem{seabed}
Ponwitayarat, W., Limkonchotiwat, P., Ng, R., Montalan, J.R., Aung, T., Ngui,
  J.G., Susanto, Y., Tjhi, W.C., Tasawong, P., Cambria, E., Chuangsuwanich, E.,
  Nutanong, S.: {SEA-BED}: How do embedding models represent {Southeast Asian}
  languages? (2025), arXiv:2508.12243

\bibitem{bm25}
Robertson, S., Zaragoza, H.: The probabilistic relevance framework: {BM25} and
  beyond. Foundations and Trends in Information Retrieval  \textbf{3}(4) (2009)

\bibitem{rust2021}
Rust, P., Pfeiffer, J., Vuli{\'c}, I., Ruder, S., Gurevych, I.: How good is
  your tokenizer? on the monolingual performance of multilingual language
  models. In: Proceedings of the 59th Annual Meeting of the Association for
  Computational Linguistics (ACL-IJCNLP) (2021)

\bibitem{sakai2006bootstrap}
Sakai, T.: Evaluating evaluation metrics based on the bootstrap. In:
  Proceedings of the 29th Annual International ACM SIGIR Conference on Research
  and Development in Information Retrieval (2006)

\bibitem{santhanam2022colbertv2}
Santhanam, K., Khattab, O., Saad-Falcon, J., Potts, C., Zaharia, M.:
  {ColBERTv2}: Effective and efficient retrieval via lightweight late
  interaction. In: Proceedings of the 2022 Conference of the North American
  Chapter of the Association for Computational Linguistics: Human Language
  Technologies (NAACL-HLT). pp. 3715--3734 (2022)

\bibitem{sastrawi}
{Sastrawi contributors}: Sastrawi: High quality stemmer library for
  {Indonesian} language. \url{https://github.com/sastrawi/sastrawi} (2016),
  {Indonesian} stemmer based on the Nazief--Adriani algorithm

\bibitem{tala2003}
Tala, F.Z.: A Study of Stemming Effects on Information Retrieval in {B}ahasa
  {I}ndonesia. Master's thesis, Institute for Logic, Language and Computation,
  University of Amsterdam (2003), {MoL-2003-02}

\bibitem{vangysel2018pytreceval}
Van~Gysel, C., de~Rijke, M.: {Pytrec\_eval}: An extremely fast {Python}
  interface to {trec\_eval}. In: Proceedings of the 41st International ACM
  SIGIR Conference on Research and Development in Information Retrieval. pp.
  873--876 (2018). \doi{10.1145/3209978.3210065}

\bibitem{me5}
Wang, L., Yang, N., Huang, X., Yang, L., Majumder, R., Wei, F.: Multilingual
  {E5} text embeddings: A technical report (2024), arXiv:2402.05672

\bibitem{wibowo2021indocollex}
Wibowo, H.A., Nityasya, M.N., Aky{\"u}rek, A.F., Fitriany, S., Aji, A.F.,
  Prasojo, R.E., Wijaya, D.T.: {IndoCollex}: A testbed for morphological
  transformation of {Indonesian} colloquial words. In: Findings of the
  Association for Computational Linguistics: ACL-IJCNLP 2021. pp. 3170--3183
  (2021). \doi{10.18653/v1/2021.findings-acl.280}

\bibitem{wilie2020indonlu}
Wilie, B., Vincentio, K., Winata, G.I., Cahyawijaya, S., Li, X., Lim, Z.Y.,
  Soleman, S., Mahendra, R., Fung, P., Bahar, S., Purwarianti, A.: {IndoNLU}:
  Benchmark and resources for evaluating {Indonesian} natural language
  understanding. In: Proceedings of the 1st Conference of the Asia-Pacific
  Chapter of the Association for Computational Linguistics and the 10th
  International Joint Conference on Natural Language Processing (AACL-IJCNLP)
  (2020)

\bibitem{wongso2025nusabert}
Wongso, W., Setiawan, D.S., Limcorn, S., Joyoadikusumo, A.: {NusaBERT}:
  Teaching {IndoBERT} to be multilingual and multicultural. In: Proceedings of
  the Second Workshop in South East Asian Language Processing. pp. 10--26
  (2025), \url{https://aclanthology.org/2025.sealp-1.2/}

\bibitem{zhang2021mrtydi}
Zhang, X., Ma, X., Shi, P., Lin, J.: {Mr. TyDi}: A multi-lingual benchmark for
  dense retrieval. In: Proceedings of the 1st Workshop on Multilingual
  Representation Learning (2021)

\bibitem{zhang2023miracl}
Zhang, X., Thakur, N., Ogundepo, O., Kamalloo, E., Alfonso-Hermelo, D., Li, X.,
  Liu, Q., Rezagholizadeh, M., Lin, J.: {MIRACL}: A multilingual retrieval
  dataset covering 18 diverse languages. Transactions of the Association for
  Computational Linguistics  \textbf{11} (2023)

\end{thebibliography}

\end{document}